\documentclass[journal]{IEEEtran}
\usepackage{amsmath,amssymb,amsthm,bm}
\usepackage{cite}
\usepackage{microtype}
\usepackage{booktabs}
\usepackage[colorlinks=true,allcolors=blue]{hyperref}
\newtheorem{theorem}{Theorem}

\title{Revisiting Beam Coherence Time for Mobile mmWave: Inter-Path Differential Doppler}

\author{Mohaned~Chraiti,
Ozgur~Ercetin,
and Ali~Ghrayeb\vspace{-1.5\baselineskip}
\thanks{M. Chraiti and O.~Ercetin  are with the Faculty of Engineering and Natural Sciences, Sabanci University ({\{mohaned.chraiti, oercetin\}@sabanciuniv.edu}). A. Ghrayeb is with College of Science and Engineering, Hamad Bin Khalifa University ({aghrayeb@hbku.edu.qa}).
 }
         }
\date{}
\begin{document}
\maketitle

% \begin{abstract}
% At millimeter-wave (mmWave) and higher frequencies, mobility induces rapid channel variations and short channel coherence times. Recent studies demonstrate that propagation directions remain stable much longer than channel coefficients, suggesting that beam coherence time can be orders of magnitude longer than channel coherence time. Beam coherence time measures how long an acquired beam configuration can be reused without updates before its beamforming loss exceeds a given threshold. In this paper, we reconsider prior analyses of beam coherence time and demonstrate that angular stability is insufficient to ensure sustained coherent beamforming gain in multipath propagation environments. Thus, the beam coherence time can be substantially shorter than suggested by existing analyses. Differential Doppler changes the relative phases of propagation paths, potentially causing substantial beamforming loss even without angular misalignment. We therefore revisit beam coherence by jointly accounting for differential Doppler, angular evolution, and multipath spatial structure. We derive analytical expressions and bounds characterizing the effects of Doppler separation, path powers, and spatial distinguishability, and extend the analysis to random mobility. Our results establish that beam coherence time can be orders of magnitude longer than channel coherence time only under narrow set of conditions, whereas differential Doppler can reduce it to a comparable timescale.
% \end{abstract}

%

\begin{abstract}
At millimeter-wave (mmWave) and higher frequencies, mobility induces rapid variations of the channel (i.e., short channel coherence times), suggesting the need for frequent pilot signaling for channel estimation. Interestingly, recent studies and experiments show that propagation directions (angles of arrival or departure) evolve much more slowly than channel coefficients, concluding that beam variations can be orders of magnitude longer than channel coherence time. This finding has motivated efforts to quantify beam coherence time as a fundamental quantity governing how frequently beam configurations must be updated under mobility to maintain the required beamforming gain. Despite these findings, inter-path differential Doppler in multipath channels has been overlooked in beam coherence-time analyses, potentially leading to overly optimistic estimates. In particular, we prove that stable propagation directions do not necessarily preserve coherent beamforming gain, as differential Doppler changes the relative phases of propagation paths even without angular misalignment. We therefore revisit beam coherence time by jointly accounting for differential Doppler, angular evolution, and multipath spatial structure. We derive analytical expressions and coherence-time bounds characterizing the effects of Doppler separation, path powers, and spatial distinguishability, and extend the analysis to random mobility. Our theoretical and numerical results establish when beam coherence time can be orders of magnitude longer than channel coherence time and when differential Doppler reduces it to a comparable timescale.
\end{abstract}


\section{Introduction}
At millimeter-wave (mmWave) and higher frequencies, wireless channels vary rapidly under mobility~\cite{clarke,goldsmith}. For example, increasing the carrier frequency from 1 to 30 GHz shortens the channel coherence time by a factor of 30, potentially increasing the channel estimation overhead accordingly~\cite{du2017,alkhateeb}. A significant recent finding establishes that rapid channel variations do not necessarily require equally frequent beam updates~\cite{va,khors,dct}. Experimental observations~\cite{Moahned} and theoretical analyses~\cite{va,khors,dct} show that propagation directions evolve up to three orders of magnitude more slowly than channel coefficients, suggesting beam coherence times substantially longer than channel coherence times~\cite{va,khors,dct,Moahned}.

Beam coherence time characterizes how long an acquired beam configuration can be reused without updates before its beamforming loss exceeds a given threshold~\cite{va,khors,dct,Moahned}. In~\cite{va}, the loss was characterized as a reduction in beamforming gain caused by beam-pointing errors as the propagation directions evolve under mobility. The analysis was extended to wideband MIMO channels with multiple scattering clusters in~\cite{khors}, where the average gain received was expressed as a weighted sum of the gains of the individual clusters under beam-pointing misalignment. The slow evolution of propagation directions was further studied in~\cite{dct} and experimentally observed at 29~GHz in~\cite{Moahned}. These studies establish a distance- and velocity-dependent angular-stability timescale, potentially orders of magnitude longer than the channel coherence time.

While promising, basing beam coherence-time analysis solely on angular stability may yield overly optimistic estimates and, consequently, excessively long beam-update intervals. An overlooked aspect is the relative phase evolution of propagation paths caused by differential Doppler in multipath channels. In particular, summing the average power contributions of individual clusters does not capture their coherent superposition, which changes as different paths experience distinct Doppler shifts, even when their pointing directions remain nearly unchanged. Consequently, a previously acquired coherent beamformer can experience substantial gain loss before significant angular misalignment occurs.

Accurate beam coherence-time estimation is essential for selecting beam-update intervals that balance signaling overhead and beamforming gain. We, therefore, revisit beam coherence time by jointly accounting for differential Doppler and angular evolution, quantifying the retained gain of an initially optimal beamformer held fixed under mobility. We first characterize beam coherence under differential Doppler with fixed arrival angles, isolating the effects of Doppler separation, path powers, and spatial distinguishability on beam coherence time. We then extend the analysis to joint Doppler and angular evolution and characterize statistical beam coherence time under random-direction mobility. The results identify when differential Doppler or angular evolution dominates beam coherence and quantify the retained beamforming gain across different propagation scenarios and beam-update intervals. They further establish when long beam-reuse intervals remain feasible and when more frequent coherent combining updates are necessary.

Section II motivates and formulates the problem, Section III analyzes differential Doppler, and Section IV addresses random mobility and joint angular--Doppler evolution. Sections V and VI present numerical results and conclusions, respectively.

\section{Beam Coherence Beyond Angular Stability}\label{sec:criterion}

\subsection{Motivating Example}

Consider a vehicle moving at $v=10$~m/s with a $20$-element uniform linear array (ULA) receiving a $30$-GHz signal. The array has half-wavelength spacing and is aligned with the direction of motion. Two equal-power rays arrive from stationary sources initially $d=80$~m away, at angles $\theta_1=60^\circ$ and $\theta_2=\cos^{-1}(0.4)\simeq66.42^\circ$. With equal initial phases and constant path amplitudes, the channel is
\begin{equation}
\mathbf h(t)=\sum_{\ell=1}^{2}e^{-j\frac{2\pi}{\lambda}[d_\ell(t)-d]}\mathbf a(\theta_\ell(t)),
\label{eq:example_channel}
\end{equation}
where $\mathbf a(\theta)=\frac{1}{\sqrt{M}}[1,e^{j\pi\cos\theta},\ldots,e^{j\pi(M-1)\cos\theta}]^{\mathsf T}$ is the array response, $M=20$, and
\begin{equation}
d_\ell(t)=\sqrt{d^2+v^2t^2-2dvt\cos\theta_\ell},
\quad
\cos\theta_\ell(t)=\frac{d\cos\theta_\ell-vt}{d_\ell(t)}.
\end{equation}
For small displacements, $d_\ell(t)-d\simeq-vt\cos\theta_\ell$, giving Doppler shifts $\nu_\ell=(v/\lambda)\cos\theta_\ell$. Assuming that the angular variation is negligible gives
\begin{equation}
\mathbf h(t)\simeq e^{j2\pi\nu_1t}\mathbf a(\theta_1)+e^{j2\pi\nu_2t}\mathbf a(\theta_2).
\end{equation}
For the chosen angles, one can easily verify that the two array responses are orthogonal, i.e., \(
\mathbf a^H(\theta_1=60^\circ)\mathbf a(\theta_2=66.42^\circ)=0.\) Thus, the normalized beamforming gain of the initial matched beam at time $t$ is
\begin{equation}
g(t)=\frac{|\mathbf h^{\mathsf H}(0)\mathbf h(t)|^2}{\|\mathbf h(0)\|^2\|\mathbf h(t)\|^2}
=\cos^2\!\left(\pi(\nu_1-\nu_2)t\right).
\label{eq:example_gain}
\end{equation}
In contrast, the multi-cluster analysis in~\cite[eq.~(16)]{khors} computes the average received gain by summing the power contributions of individual clusters,
\begin{equation}
\sum_{\ell=1}^{2}z_\ell
\sum_{k=1}^{2}
\left|\mathbf a^{\mathsf H}(\theta_k)
\mathbf a(\theta_\ell(t))\right|^2\end{equation}
where $z_\ell$ accounts for cluster power and normalization. Thus, this average gain captures angular stability but not the reuse time of an initially matched coherent beamformer. In contrast,~\eqref{eq:example_gain} shows that differential Doppler can reduce coherent beamforming gain even with fixed arrival angles.

% Thus, the gain remains nearly unchanged for stable arrival angles.  whereas~\eqref{eq:example_gain} shows that differential Doppler can reduce coherent beamforming gain even with fixed arrival angles.

Table~\ref{tab:motivating} compares the beamforming gain under angular evolution alone and joint angular--Doppler evolution. After just $4$~ms, the arrival angles change by less than $0.03^\circ$, yet the initial matched beam loses more than $10$~dB due to differential Doppler. Thus, beam coherence can be limited by relative path-phase evolution even when angular misalignment is negligible.

\subsection{Channel Model and Coherence Criterion}

Consider a narrowband link with an $M$-antenna receiver,
\begin{equation}
\mathbf y(t)=\mathbf h(t)s(t)+\mathbf n(t),
\label{eq:signal}
\end{equation}
where $\mathbf h(t)\in\mathbb C^M$ is the channel vector, $s(t)$ is the transmitted symbol, and $\mathbf n(t)$ is receiver noise. The multipath channel is expressed as
\begin{equation}
\mathbf h(t)=\sum_{\ell=1}^{L}\alpha_\ell(t)\mathbf a_\ell(t),
\label{eq:paths}
\end{equation}
where $\alpha_\ell(t)$ is the complex gain of the $\ell$-th path and $\mathbf a_\ell(t)$ is its unit-norm spatial signature. Differential Doppler changes the relative phases of the path gains, while angular evolution changes their spatial signatures, which need not be orthogonal.

For a unit-norm combining vector $\mathbf w$, the beamforming gain is $|\mathbf w^{\mathsf H}\mathbf h(t)|^2$, maximized by the matched beam $\mathbf u(t)=\mathbf h(t)/\|\mathbf h(t)\|$. If the beam acquired at $t_0$ remains fixed, its normalized beamforming gain at time $t$ is
\begin{equation}
g(t_0,t)=\frac{|\mathbf h^{\mathsf H}(t_0)\mathbf h(t)|^2}{\|\mathbf h(t_0)\|^2\|\mathbf h(t)\|^2}.
\label{eq:gain}
\end{equation}
This measure quantifies beamforming loss relative to the optimal gain. It is invariant to common phase evolution, including common Doppler.

For a minimum normalized gain $\eta\in(0,1)$, the beam coherence time is defined as
\begin{equation}
T_{\mathrm B}(t_0;\eta)=\inf\{\tau>0:g(t_0,t_0+\tau)<\eta\},
\label{eq:first}
\end{equation}
where $\inf\varnothing=\infty$. The threshold $\eta=1/2$ corresponds to a $3$-dB beamforming loss.

\begin{table}[t]
\centering
\caption{Retained beam gain under angular and joint angular--Doppler evolution.}
\label{tab:motivating}
\begin{tabular}{cccc}
\hline
Time (ms) & Angular (\%) & Joint (\%) & Joint (dB)\\
\hline
0 & 100.00 & 100.00 & 0.00\\
1 & 100.00 & 90.44 & -0.44\\
2 & 100.00 & 65.42 & -1.84\\
4 & 99.99 & 9.50 & -10.22\\
\hline
\end{tabular}
\end{table}

%The bound is tight, with equality for two equal-power orthogonal paths whose Doppler shifts correspond to the two extremes. If all paths have the same Doppler shift, $g(0,t)=1$ for all $t$.

\section{Beam Coherence Under Mobility}\label{sec:general}
\subsection{Differential-Doppler-Limited Beam Coherence}

We first isolate the effect of differential Doppler by assuming fixed propagation directions. For the multipath channel in~\eqref{eq:paths}, let
\begin{equation}
\alpha_\ell(t)=\alpha_\ell(0)e^{j2\pi\nu_\ell t},
\end{equation}
where $\nu_\ell=(v/\lambda)\cos\theta_\ell$ is the Doppler shift of path $\ell$, $v$ is the receiver speed, $\lambda$ is the wavelength, and $\theta_\ell$ is the arrival angle relative to the direction of motion.

Even with fixed arrival directions, different Doppler shifts cause the relative path phases to change over time. The differential Doppler between paths $\ell$ and $k$ is
\begin{equation}
\nu_\ell-\nu_k=\frac{v}{\lambda}\left(\cos\theta_\ell-\cos\theta_k\right).
\end{equation}

\begin{theorem}[Differential-Doppler coherence time]\label{th:variance}
Suppose the spatial signatures are fixed and orthonormal, $\mathbf a_\ell^{\mathsf H}\mathbf a_k=0$ for $\ell\ne k$.
The normalized beamforming gain of the initially optimal beam at time $t$ is
\begin{equation}
g(0,t)=1-\frac{4\displaystyle\sum_{\ell<k}|\alpha_\ell(0)|^2|\alpha_k(0)|^2\sin^2\!\big(\pi(\nu_\ell-\nu_k)t\big)}{\left(\displaystyle\sum_{\ell=1}^{L}|\alpha_\ell(0)|^2\right)^2}.
\label{eq:orthog}
\end{equation}
If the Doppler shifts are not all equal, the beam coherence time satisfies
\begin{equation}
T_{\mathrm B}(0;\eta)\ge\frac{\arccos\sqrt\eta}{\pi\left(\max_\ell\nu_\ell-\min_\ell\nu_\ell\right)}.
\label{eq:sharp}
\end{equation}
\end{theorem}

\begin{proof}
Since the spatial signatures are orthogonal and the path amplitudes remain constant, the channel power is
\begin{equation}
\|\mathbf h(t)\|^2=\sum_{\ell=1}^{L}|\alpha_\ell(0)|^2,
\end{equation}
while the channel inner product is
\begin{equation}
\mathbf h^{\mathsf H}(0)\mathbf h(t)=\sum_{\ell=1}^{L}|\alpha_\ell(0)|^2e^{j2\pi\nu_\ell t}.
\end{equation}
Expanding its squared magnitude gives
\begin{align}
&|\mathbf h^{\mathsf H}(0)\mathbf h(t)|^2
=\sum_{\ell=1}^{L}|\alpha_\ell(0)|^4 \notag\\
&\quad+2\sum_{\ell<k}|\alpha_\ell(0)|^2|\alpha_k(0)|^2 \times\cos\!\left(2\pi(\nu_\ell-\nu_k)t\right).
\end{align}
Substituting into~\eqref{eq:gain} and using $1-\cos(2x)=2\sin^2x$ gives~\eqref{eq:orthog}.

To establish the coherence-time bound, let $\nu_{\max}$ and $\nu_{\min}$ denote the maximum and minimum Doppler shifts, with $\nu_{\max}>\nu_{\min}$. Since a common phase rotation does not affect the retained gain, we can remove the phase corresponding to the midpoint of these shifts. For
\begin{equation}
0\le t\le\frac{1}{2(\nu_{\max}-\nu_{\min})},
\end{equation}
the resulting phases lie within $[-\pi/2,\pi/2]$. The magnitude of the channel inner product therefore satisfies
\begin{align}
&\left|\sum_{\ell=1}^{L}|\alpha_\ell(0)|^2e^{j2\pi\nu_\ell t}\right| \notag\\
&\quad\ge\sum_{\ell=1}^{L}|\alpha_\ell(0)|^2
\cos\!\left(2\pi\left(\nu_\ell-\frac{\nu_{\max}+\nu_{\min}}{2}\right)t\right) \notag\\
&\quad\ge\cos\!\left(\pi(\nu_{\max}-\nu_{\min})t\right)
\sum_{\ell=1}^{L}|\alpha_\ell(0)|^2.
\end{align}
Normalizing by the constant channel power and squaring yields
\begin{equation}
g(0,t)\ge\cos^2\!\left(\pi(\nu_{\max}-\nu_{\min})t\right).
\end{equation}
Hence, the retained gain cannot fall below $\eta$ before
\begin{equation}
t=\frac{\arccos\sqrt{\eta}}{\pi(\nu_{\max}-\nu_{\min})},
\end{equation}
which proves~\eqref{eq:sharp}.

To show that the bound is tight, consider two equal-power orthogonal paths with Doppler shifts $\nu_{\min}$ and $\nu_{\max}$. In this case,
\begin{equation}
g(0,t)=\cos^2\!\left(\pi(\nu_{\max}-\nu_{\min})t\right),
\end{equation}
and the first threshold crossing occurs at the bound in~\eqref{eq:sharp}. Finally, if all Doppler shifts are equal, the channel changes only by a common phase rotation, leaving $g(0,t)=1$ for all $t$.
\end{proof}

\subsection{Exact Beam Coherence for Two Propagation Paths}

Consider two propagation paths with fixed arrival directions and $\alpha_\ell(t)=\alpha_\ell(0)e^{j2\pi\nu_\ell t}$. The normalized beamforming loss of the initial matched beam is $1-g(0,t)$. For the two-path channel, expanding the Gram determinant gives
\begin{equation}
\begin{aligned}
&\|\mathbf h(0)\|^2\|\mathbf h(t)\|^2
-|\mathbf h^{\mathsf H}(0)\mathbf h(t)|^2\\
&=|\alpha_1(0)\alpha_2(0)|^2
\left(1-|\mathbf a_1^{\mathsf H}\mathbf a_2|^2\right)\times
\left|e^{j2\pi\nu_1t}-e^{j2\pi\nu_2t}\right|^2.
\end{aligned}
\end{equation}
Using $|e^{jx}-e^{jy}|^2=4\sin^2((x-y)/2)$, the normalized SNR loss becomes

\begin{equation}
\begin{aligned}
&1-g(0,t)\\
&=
\frac{4|\alpha_1(0)\alpha_2(0)|^2}
{\|\mathbf h(0)\|^2\|\mathbf h(t)\|^2}
\times\underbrace{
\left(1-|\mathbf a_1^{\mathsf H}\mathbf a_2|^2\right)
}_{\text{Spatial distinguishability}}
\times\underbrace{
\sin^2\!\left(\pi(\nu_1-\nu_2)t\right)
}_{\text{Differential Doppler}}.
\end{aligned}
\label{eq:twoexact}
\end{equation}
%}_{\substack{\text{Path powers and}\\\text{coherent interference}}}
The loss in~\eqref{eq:twoexact} depends on path powers, spatial correlation, and Doppler separation. The spatial factor is maximal for orthogonal paths and vanishes for collinear spatial signatures. %However, greater spatial correlation does not necessarily reduce the normalized loss, since coherent interference also affects the channel power.

% The loss in~\eqref{eq:twoexact} depends on the relative path powers, spatial correlation, and Doppler separation. For orthogonal paths, $\mathbf a_1^{\mathsf H}\mathbf a_2=0$, and the spatial factor reaches its maximum. It decreases as the path signatures become more correlated and vanishes when they are collinear. However, stronger spatial correlation does not necessarily imply smaller normalized loss, as coherent interference also affects the instantaneous channel power.

\subsubsection{Equal-Power Paths}

For two equal-power orthogonal paths with $\nu_1\ne\nu_2$, the exact beam coherence time follows from~\eqref{eq:orthog} as
\begin{equation}
T_{\mathrm B}(0;\eta)=
\frac{\lambda\arccos\sqrt{\eta}}
{\pi v|\cos\theta_1-\cos\theta_2|}.
\label{eq:twocoequal}
\end{equation}
For the $3$-dB loss criterion, this simplifies to
\begin{equation}
T_{\mathrm B}(0;1/2)=
\frac{\lambda}{4v|\cos\theta_1-\cos\theta_2|}.
\label{eq:twocoherence}
\end{equation}
Thus, even with fixed arrival directions, beam coherence time depends on wavelength, receiver velocity, and the Doppler separation between the paths.

\subsubsection{Unequal-Power Paths}
To examine the effect of power imbalance, we note that $\sin^2(\pi(\nu_1-\nu_2)t)\leq 1$. For two orthogonal paths, \eqref{eq:twoexact} therefore gives
\begin{equation}
\begin{aligned}
g(0,t)
&\geq 1-\frac{4|\alpha_1(0)|^2|\alpha_2(0)|^2}
{\left(|\alpha_1(0)|^2+|\alpha_2(0)|^2\right)^2}\\
&=\frac{\left(|\alpha_1(0)|^2-|\alpha_2(0)|^2\right)^2}
{\left(|\alpha_1(0)|^2+|\alpha_2(0)|^2\right)^2}.
\end{aligned}
\label{eq:twomin}
\end{equation}
The bound is tight when the Doppler shifts differ, with equality whenever the relative phase difference reaches an odd multiple of $\pi$. Assuming $|\alpha_1(0)|^2\geq|\alpha_2(0)|^2$, requiring the lower bound to be at least $1/2$ gives
\begin{equation}
\frac{|\alpha_1(0)|^2}{|\alpha_2(0)|^2}
\geq 3+2\sqrt{2},
\label{eq:dominance}
\end{equation}
corresponding to a power difference of approximately $7.66$~dB. Thus, when one path is sufficiently stronger than the other, differential Doppler alone cannot cause a $3$-dB beamforming loss, regardless of the Doppler separation. Under joint Doppler and angular evolution, however, the beamforming loss can still exceed $3$~dB.

\section{Beam Coherence Timescales Under Mobility}\label{sec:mobility}

We now characterize beam coherence under random receiver mobility and examine the joint effects of differential Doppler and angular evolution.

\subsection{Statistical Beam Coherence Under Random Mobility}

We characterize statistical beam coherence using the mean normalized beamforming gain,
\begin{equation}
C_{\mathrm B}(t)=\mathbb E[g(0,t)],\qquad
T_{\mathrm B}^{\mathrm{mean}}(\eta)
=\inf\{t>0:C_{\mathrm B}(t)<\eta\}.
\label{eq:mean}
\end{equation}
Unlike the instantaneous coherence criterion in~\eqref{eq:first}, this measures the first threshold crossing of the mean gain.

Consider a receiver moving at speed $v$ along a straight line with a uniformly distributed heading $\beta\in[0,2\pi)$. Let $\varphi_\ell$ denote the direction of path $\ell$ relative to a fixed reference. Assuming locally constant propagation directions and a fixed array orientation, the Doppler shift is
\begin{equation}
\nu_\ell(\beta)=\frac{v}{\lambda}
\cos(\varphi_\ell-\beta).
\label{eq:randomdoppler}
\end{equation}
The Doppler difference between two paths becomes
\begin{equation}
\begin{aligned}
\nu_\ell-\nu_k
=\frac{2v}{\lambda}
\sin\frac{\varphi_\ell-\varphi_k}{2}
\sin\left(\beta-\frac{\varphi_\ell+\varphi_k}{2}\right).
\end{aligned}
\end{equation}
Using the Bessel-function identity
\begin{equation}
J_0(x)=\frac{1}{2\pi}\int_0^{2\pi}
\cos(x\sin\beta)\,d\beta,
\end{equation}
averaging the differential-Doppler term gives
\begin{equation}
\begin{aligned}
&\mathbb E_\beta\left[
\cos\left(2\pi(\nu_\ell-\nu_k)t\right)
\right]\\
&\qquad=J_0\!\left(
\frac{4\pi vt}{\lambda}
\left|\sin\frac{\varphi_\ell-\varphi_k}{2}\right|
\right).
\end{aligned}
\end{equation}
Thus, averaging the exact multipath gain in~\eqref{eq:orthog} over the receiver heading yields
\begin{equation}
\begin{aligned}
C_{\mathrm B}(t)=1-
&\frac{2}{
\left(\sum_{\ell=1}^{L}|\alpha_\ell(0)|^2\right)^2
}\sum_{\ell<k}
|\alpha_\ell(0)|^2|\alpha_k(0)|^2\\
&\times\left[
1-J_0\!\left(
\frac{4\pi vt}{\lambda}
\left|\sin\frac{\varphi_\ell-\varphi_k}{2}\right|
\right)
\right].
\end{aligned}
\label{eq:bessel}
\end{equation}
This expression shows how Doppler separation, path powers, and propagation directions determine the mean beamforming gain.

For two equal-power orthogonal paths,~\eqref{eq:bessel} reduces to
\begin{equation}
C_{\mathrm B}(t)=\frac12\left[
1+J_0\!\left(
\frac{4\pi vt}{\lambda}
\left|\sin\frac{\varphi_1-\varphi_2}{2}\right|
\right)\right].
\label{eq:randomtwo}
\end{equation}
Using the first positive zero of $J_0$, approximately $2.4048$, the mean $3$-dB beam coherence time is
\begin{equation}
T_{\mathrm B}^{\mathrm{mean}}(1/2)=
\frac{2.4048\,\lambda}
{4\pi v\left|\sin\frac{\varphi_1-\varphi_2}{2}\right|},
\label{eq:randomhalf}
\end{equation}
for nonzero angular separation. At $v=10$~m/s, $\lambda=1$~cm, and an angular separation of $60^\circ$, this gives $0.383$~ms. For comparison, the conventional isotropic-scattering channel correlation $J_0(2\pi vt/\lambda)$ yields a $3$-dB power-correlation coherence time of $T_c\simeq0.179\lambda/v=0.179$~ms.

\subsection{Joint Doppler and Angular Evolution}

The preceding statistical analysis assumes locally fixed propagation directions. Under receiver mobility, however, both the path phases and spatial signatures evolve. Consider a receiver moving at constant speed $v$ along a straight line, with stationary propagation sources. Let $d_\ell(t)$ and $\theta_\ell(t)$ denote the distance and arrival angle of path $\ell$, measured relative to the direction of motion. The Doppler shift and angular rate are
\begin{equation}
\nu_\ell(t)=\frac{v}{\lambda}\cos\theta_\ell(t),
\qquad
\frac{d\theta_\ell(t)}{dt}
=\frac{v}{d_\ell(t)}\sin\theta_\ell(t).
\label{eq:motion}
\end{equation}
Assuming constant path amplitudes, the complex path gains evolve as
\begin{equation}
\alpha_\ell(t)=\alpha_\ell(0)
e^{-j\frac{2\pi}{\lambda}[d_\ell(t)-d_\ell(0)]}.
\label{eq:physicalphase}
\end{equation}
Substituting~\eqref{eq:physicalphase} and the time-varying spatial signatures into~\eqref{eq:paths} and~\eqref{eq:gain} gives the exact beamforming gain under joint Doppler and angular evolution. The beam coherence time then follows from~\eqref{eq:first}, without assuming orthogonal paths.

To distinguish the two effects, we consider the angular-only and Doppler-only reference channels
\begin{equation}
\begin{aligned}
\mathbf h_{\mathrm A}(t)&=\sum_{\ell=1}^{L}\alpha_\ell(0)\mathbf a_\ell(t),\\
\mathbf h_{\mathrm D}(t)&=\sum_{\ell=1}^{L}\alpha_\ell(t)\mathbf a_\ell(0).
\end{aligned}
\label{eq:referencechannels}
\end{equation}
The first retains the initial relative path phases while allowing the spatial signatures to evolve, whereas the second retains the initial spatial signatures while allowing the path phases to evolve. Both coincide with the joint channel at $t=0$. Their individual beamforming losses do not generally add, since the path phases and spatial signatures jointly determine the channel correlation.

For a single propagation path, the Doppler-induced phase does not affect the normalized beamforming gain. For a half-wavelength ULA aligned with the direction of motion, the gain depends only on angular evolution:
\begin{equation}
g(t,t+\tau)=
\frac{
\sin^2\!\left(\frac{M\pi}{2}
[\cos\theta_1(t+\tau)-\cos\theta_1(t)]\right)
}{
M^2\sin^2\!\left(\frac{\pi}{2}
[\cos\theta_1(t+\tau)-\cos\theta_1(t)]\right)
},
\label{eq:geometricgain}
\end{equation}
with the continuous limiting value used when the denominator vanishes. From~\eqref{eq:motion}, for small displacements,
\begin{equation}
\cos\theta_1(t+\tau)-\cos\theta_1(t)
\simeq-\frac{v\tau}{d_1(t)}\sin^2\theta_1(t).
\end{equation}
Using the first $3$-dB crossing of~\eqref{eq:geometricgain}, the geometric beam coherence time for a sufficiently large ULA is
\begin{equation}
T_{\mathrm B}^{\mathrm{geom}}(t;1/2)
\simeq\frac{0.886\,d_1(t)}
{Mv\sin^2\theta_1(t)},
\label{eq:singlegeometric}
\end{equation}
provided $vT_{\mathrm B}^{\mathrm{geom}}\ll d_1(t)$ and $\sin\theta_1(t)\ne0$. This recovers the distance-dependent geometric coherence scale.

In contrast, for two equal-power orthogonal paths with fixed spatial signatures,~\eqref{eq:twocoherence} gives the exact differential-Doppler coherence time,
\begin{equation}
T_{\mathrm B}^{\mathrm{Doppler}}(1/2)
=\frac{\lambda}
{4v|\cos\theta_1-\cos\theta_2|}.
\label{eq:coherencescales}
\end{equation}
The two results identify distinct coherence timescales: angular evolution is governed by propagation distance and array aperture, whereas differential Doppler is governed by wavelength and the separation of the projected path directions. Consequently, in multipath channels with spatially distinguishable paths of comparable power, the beamforming gain can decrease substantially before appreciable angular misalignment occurs. Under joint evolution, the exact coherence time is determined by~\eqref{eq:gain} and~\eqref{eq:first}, rather than by either timescale independently.

\section{Numerical Results}\label{sec:results}

We evaluate the beam gain degradation in~\eqref{eq:gain} at $30$~GHz with a half-wavelength ULA and receiver speed $v=10$~m/s. We consider $2000$ independent realizations per scenario, with stationary propagation sources randomly distributed over an annulus of radii $30$--$100$~m and independent, uniformly distributed initial path phases. At each beam acquisition, we determine the optimal matched beamformer and compare its coherence time under the angular-only reference motivated by~\cite{va,khors}, which neglects differential Doppler, and the proposed joint angular--Doppler model. Both account for evolving propagation directions, while the actual beam gain degradation is also depending on the differential Doppler effect. For comparison, the $3$-dB channel power-correlation time under isotropic scattering is $T_c\simeq 0.179\lambda/v=0.179$~ms~\cite{goldsmith}.

Table~\ref{tab:power_imbalance} considers two-ray realizations with arrival angles uniformly distributed between $30^\circ$ and $150^\circ$. We vary the inter-path power gap $\gamma=10\log_{10}(P_1/P_2)$~dB, where $P_1\geq P_2$, approaching single-path propagation as $\gamma$ increases. For each realization, we determine the first $3$-dB coherence times $T_{\mathrm B}^{\mathrm A}$ and $T_{\mathrm B}^{\mathrm J}$ under the angular-only and joint models, respectively. We also report $F_{3\mathrm{dB}}^{\mathrm A}$, the fraction of the angular-based update interval during which the actual beamforming gain falls below the $3$-dB threshold.

For equal-power paths ($\gamma=0$), the angular-only reference predicts a median coherence time of $394$~ms, compared with only $0.447$~ms under joint evolution. Consequently, the actual gain falls below the required threshold for approximately $57\%$ of the angular-based update interval. Although the first threshold crossing occurs much earlier, differential Doppler causes cyclic relative-phase evolution, resulting in periodic gain loss and recovery and explaining why the violation fraction is not close to $100\%$. As $\gamma$ increases, differential-Doppler-induced loss decreases, allowing longer beam-reuse intervals. At $\gamma=15$~dB, the joint coherence time reaches $398$~ms, approaching the angular-only estimate of $434$~ms.

Table~\ref{tab:random_reflectors} extends the evaluation to $L$ propagation paths, with sources uniformly distributed over the full annulus and received path powers following inverse-square distance attenuation. We report the median first $3$-dB coherence time using finite-array spatial signatures without assuming orthogonality. For a single path, both models coincide, since Doppler introduces only a common phase rotation. In multipath channels, however, the angular-only reference can overestimate coherence time by more than three orders of magnitude. These results establish when long beam-reuse intervals remain feasible and when differential Doppler must be accounted for to maintain the required beamforming gain.

\begin{table}[t]
\centering
\caption{Median beam coherence time and $3$-dB violation fraction versus inter-path power gap.}
\label{tab:power_imbalance}
\scriptsize
\setlength{\tabcolsep}{2.5pt}
\renewcommand{\arraystretch}{1.15}
\begin{tabular}{@{}cccccc@{}}
\toprule
& \multicolumn{2}{c}{Angular-only reference}
& \multicolumn{2}{c}{Joint model} & Ratio\\
\cmidrule(lr){2-3}\cmidrule(lr){4-5}
$\gamma$ (dB)
& $T_{\mathrm B}^{\mathrm A}$ (ms)
& $F_{3\mathrm{dB}}^{\mathrm A}$ (\%)
& $T_{\mathrm B}^{\mathrm J}$ (ms)
& $F_{3\mathrm{dB}}^{\mathrm J}$ (\%)
& $T_{\mathrm B}^{\mathrm A}/T_{\mathrm B}^{\mathrm J}$\\
\midrule
$0$  & $394.2$ & $57.4$ & $0.447$ & $0$ & $882$\\
$3$  & $393.5$ & $54.4$ & $0.510$ & $0$ & $772$\\
$6$  & $425.8$ & $43.6$ & $0.675$ & $0$ & $631$\\
$8$  & $430.6$ & $24.6$ & $142.4$ & $0$ & $3.02$\\
$10$ & $431.2$ & $13.2$ & $297.1$ & $0$ & $1.45$\\
$15$ & $434.4$ & $3.6$  & $397.8$ & $0$ & $1.09$\\
\bottomrule
\end{tabular}
\end{table}

\begin{table}[t]
\centering
\caption{Median first $3$-dB beam coherence time versus number of propagation paths.}
\label{tab:random_reflectors}
\footnotesize
\setlength{\tabcolsep}{5pt}
\renewcommand{\arraystretch}{1.15}
\begin{tabular}{@{}ccccc@{}}
\toprule
& Angular ref. & \multicolumn{2}{c}{Joint model} & Ratio\\
\cmidrule(lr){3-4}
$L$ & $T_{\mathrm B}^{\mathrm A}$ (ms)
& \multicolumn{2}{c}{$T_{\mathrm B}^{\mathrm J}$ (ms)}
& $T_{\mathrm B}^{\mathrm A}/T_{\mathrm B}^{\mathrm J}$\\
\cmidrule(lr){3-4}
& $M=20$ & $M=10$ & $M=20$ & $M=20$\\
\midrule
$1$ & $596.2$ & $1191.9$ & $596.2$ & $1$\\
$2$ & $449.8$ & $0.438$ & $0.430$ & $1045$\\
$3$ & $411.3$ & $0.284$ & $0.274$ & $1501$\\
$4$ & $385.9$ & $0.255$ & $0.248$ & $1553$\\
$5$ & $363.9$ & $0.247$ & $0.236$ & $1541$\\
$6$ & $353.7$ & $0.234$ & $0.223$ & $1586$\\
$7$ & $342.0$ & $0.228$ & $0.219$ & $1562$\\
\bottomrule
\end{tabular}
\end{table}

\section{Conclusion}\label{sec:conclusion}

This paper revisited beam coherence time in mobile multipath channels by jointly accounting for differential Doppler and angular evolution. We showed that differential Doppler can significantly reduce coherent beamforming gain even with stable arrival directions. Analytical expressions and bounds characterized the effects of Doppler separation, path powers, and spatial distinguishability, with extensions to joint evolution and random mobility. Numerical results revealed two distinct coherence timescales: a distance-dependent geometric scale and a wavelength-dependent differential-Doppler scale, with path-power imbalance determining the dominant effect. These findings establish that angular stability alone is insufficient to determine beam-reuse intervals when the initially optimal combining weights remain fixed.

\bibliographystyle{IEEEtran}
\bibliography{IEEEabrv,beam_coherence_refs}
\end{document}